\documentclass[letterpaper, 10 pt, conference]{ieeeconf}  

\IEEEoverridecommandlockouts                              

\usepackage{graphicx}
\usepackage{float}
\usepackage{booktabs}
\usepackage{cite}

\usepackage{color} 
\usepackage{soul}
\usepackage{pgfplots}
\pgfplotsset{compat=1.18} 

\title{\LARGE \bf
Explainable Machine Learning for Cardiovascular Disease Prediction in the Jackson Heart Study Incorporating Clinical and Social Determinants of Health
}

\author{Rana Raza Mehdi$^{1}$, Agastya Todi$^{2}$, Prathmesh Bhatt$^{1}$, Kyle J. Myers$^{1}$, and Reza Avazmohammadi$^{1}$%
\thanks{$^{1}$Department of Biomedical Engineering, Texas A\&M University, College Station, TX, USA}%
\thanks{$^{2}$Department of Computer Science and Engineering, Texas A\&M University, College Station, TX, USA}
}

\begin{document}

\maketitle
\thispagestyle{empty}
\pagestyle{empty}


\begin{abstract}
Cardiovascular disease (CVD) remains a leading cause of morbidity and mortality, with a disproportionate burden among African American populations. We used baseline (Visit 1) data from 3,883 participants in the Jackson Heart Study to develop machine learning (ML) models for predicting incident heart failure, coronary heart disease, stroke, and composite CVD outcomes. Predictors included clinical variables and social determinants of health (SDOH) spanning socioeconomic, psychosocial, behavioral, and environmental domains. The cohort was divided into training, validation, and held-out test sets (70/15/15), and multiple ML approaches, including logistic regression, random forest, XGBoost, multilayer perceptron (MLP), FT-Transformer, and TabNet, were evaluated. For composite CVD prediction, XGBoost, random forest, MLP, and FT-Transformer achieved comparable discrimination (AUROC approximately 0.80--0.82), outperforming logistic regression. SHAP (SHapley Additive Explanations) analysis of the XGBoost model identified age, left ventricular mass, lung function, hypertension, diabetes mellitus, and hemoglobin A1c among the most influential predictors. Although clinical variables remained dominant, socioeconomic, psychosocial, behavioral, and environmental variables also demonstrated measurable contributions, suggesting that SDOH provide complementary information beyond traditional clinical risk factors. These findings support integrating SDOH with clinical variables to enable interpretable ML-based cardiovascular risk stratification in African American adults.

\indent \textit{Clinical relevance}— Machine learning models integrating social determinants of health and clinical variables may support more personalized and context-aware cardiovascular risk assessment in underrepresented populations while providing interpretable insights into cardiovascular risk factors.
\end{abstract}

\setlength{\belowcaptionskip}{-6pt}
\begin{figure*}[t]
    \centering
    \includegraphics[width=\textwidth]{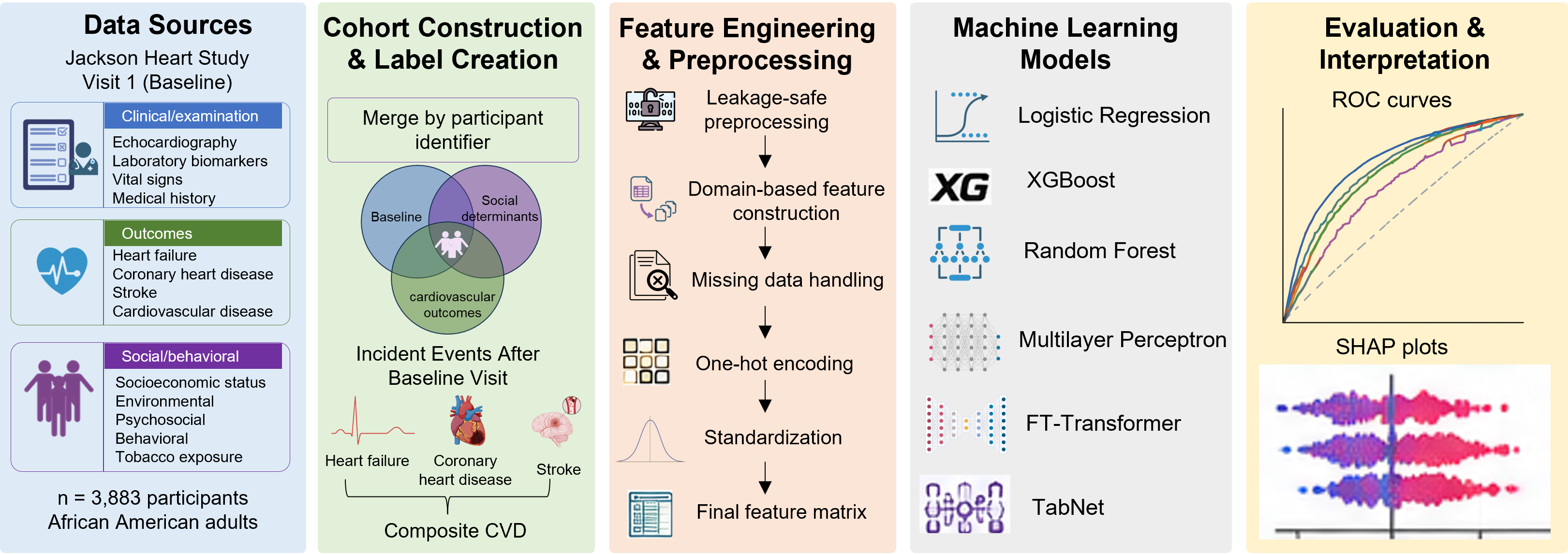}
    \caption{Overview of the machine learning (ML) framework for cardiovascular disease prediction using Jackson Heart Study (JHS) baseline data. The workflow includes cohort construction, integration of clinical and social determinants of health (SDOH) variables, leakage-aware preprocessing, and stratified train/validation/test splitting. Traditional and advanced ML models were evaluated for incident CVD prediction using AUROC, and SHAP-based interpretation of predictive feature contributions across clinical and nonclinical domains.}
    \label{fig:workflow}
\end{figure*}

\section{INTRODUCTION}

Cardiovascular disease (CVD) remains the leading cause of mortality in the United States and contributes substantially to global morbidity and healthcare burden \cite{mensah-2018, ferdinand-2017}. African American adults experience a disproportionate burden of hypertension, heart failure, and stroke, along with earlier disease onset and worse cardiovascular outcomes compared with other racial and ethnic groups \cite{mensah-2018, goff-2016}. Existing risk prediction approaches primarily emphasize biomedical risk factors and may not fully capture the broader social and environmental contributors to cardiovascular risk in underrepresented populations.

Increasing evidence suggests that social determinants of health (SDOH), including socioeconomic status, health insurance, psychosocial stress, behavioral factors, and neighborhood environment, play an important role in cardiovascular outcomes and may partially explain observed disparities \cite{powell-2022,hines-2023}. However, these factors are rarely integrated into conventional cardiovascular risk prediction frameworks. Machine learning (ML) approaches provide a flexible framework for modeling complex and potentially nonlinear interactions between clinical variables and SDOH \cite{neelakantan2025intracardiac, mehdi2025non}; however, concerns regarding interpretability and clinical applicability continue to limit broader adoption.

The Jackson Heart Study (JHS), a large community-based cohort of African American adults, provides a well-suited cohort to investigate these challenges through comprehensive baseline phenotyping and adjudicated long-term cardiovascular outcomes \cite{taylor-2005}. In this study, we developed and compared traditional and advanced ML models for incident CVD prediction using baseline predictors, including logistic regression, random forest, XGBoost, multilayer perceptron (MLP), FT-Transformer, and TabNet models \cite{mehdi-2023machine, mehdi-2023comparison}. Predictors were organized into clinical, socioeconomic, psychosocial, behavioral, and environmental domains to evaluate the complementary contribution of SDOH beyond conventional clinical risk factors. To improve model interpretability, we applied SHAP (SHapley Additive Explanations) analysis to characterize the relative importance of predictive features and domains \cite{nohara-2022}.

\section{Methodology}

\subsection{Study cohort and outcome definition}

This study used baseline (Visit 1) data from the JHS, a longitudinal community-based cohort of African American adults established to investigate cardiovascular disease (CVD) risk factors and outcomes. Participants with available baseline predictor variables and adjudicated follow-up outcome data were included in the analysis. Binary outcome labels were constructed for incident heart failure (HF), coronary heart disease (CHD), stroke, and composite CVD, defined as the occurrence of any of these incident events during follow-up. The final cohort consisted of 3,883 participants, including 660 individuals (17.0\%) who experienced at least one incident CVD event (Table~\ref{tab:baseline_domains}). An overview of the complete data-processing, modeling, and interpretation framework is shown in Fig.~1.

\setlength{\abovecaptionskip}{2pt}   
\setlength{\belowcaptionskip}{0pt}   
\begin{table}[!b]  
\centering
\caption{Cohort characteristics and selected baseline predictors.
CHD: coronary heart disease; HF: heart failure; CVD: cardiovascular disease.}
\label{tab:baseline_domains}
\begin{tabular}{p{3.6cm}p{2.3cm}p{2.0cm}}
\toprule
Measure & Value & Notes \\
\midrule
\multicolumn{3}{l}{\textbf{Cohort composition}} \\
Total participants & 3,883 & 100\% \\
Any incident CVD event & 660 & 17.0\% \\
No CVD event & 3,223 & 83.0\% \\
CHD events & 258 & subset of CVD \\
HF events & 372 & subset of CVD \\
Stroke events & 222 & subset of CVD \\
\midrule
\multicolumn{3}{l}{\textbf{Selected predictors (mean ± standard deviation or count [\%])}} \\
Age (years) & 55.20 $\pm$ 12.82 & Standard clinical \\
Any health insurance & 3366 (86.7\%) & Socioeconomic \\
Health insurance type (score) & 2.74 $\pm$ 3.15 & Socioeconomic \\
Close friends/relatives (number) & 21.38 $\pm$ 13.91 & Psychosocial \\
Global stress score & 5.15 $\pm$ 4.45 & Psychosocial \\
\% below poverty (tract) & 24 $\pm$ 13 & Environmental \\
Neighborhood problems (score) & 1.57 $\pm$ 0.19 & Environmental \\
\bottomrule
\end{tabular}
\end{table}

\subsection{Predictors and preprocessing}

Baseline predictors were grouped into five domains: clinical, socioeconomic, psychosocial, behavioral, and environmental. Clinical variables included demographics, anthropometric measurements, cardiovascular history, blood pressure, laboratory biomarkers, electrocardiographic measurements, echocardiographic parameters, medication use, and cardiometabolic risk factors. Socioeconomic variables included education, income, employment, and health-insurance status. Psychosocial variables included measures of perceived stress, depressive symptoms, social support, and social cohesion. Behavioral variables included smoking- and physical activity-related measures, while environmental variables characterized neighborhood context and residential characteristics.

To minimize information leakage, post-baseline outcome-derived variables and event-related features were excluded before model development. Continuous variables were imputed using median imputation, whereas categorical variables were imputed using the most frequent category. Categorical features were one-hot encoded, and continuous variables were standardized within the preprocessing pipeline. All preprocessing operations were performed within training pipelines to avoid data leakage during model evaluation.

\begin{figure*}[t]
    \centering
    \includegraphics[width=\textwidth]{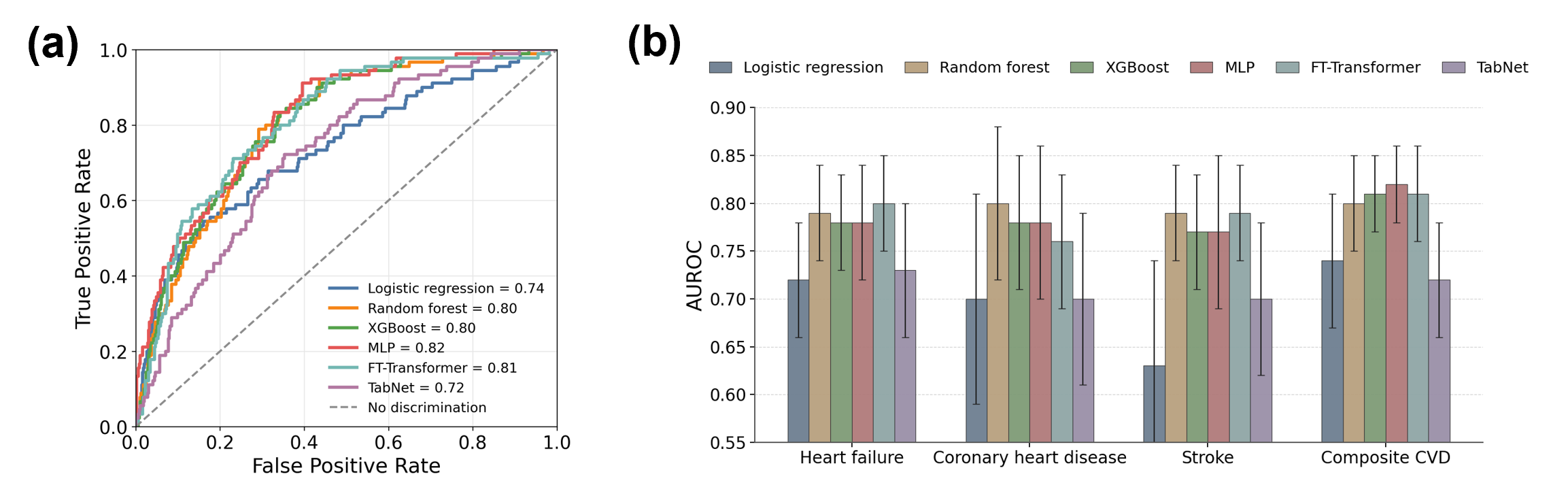}
    \caption{Comparative predictive performance of traditional and advanced machine learning models for cardiovascular disease prediction. (a) Receiver operating characteristic (ROC) curves for composite cardiovascular disease prediction on the held-out test set. (b) AUROC comparison across heart failure, coronary heart disease, stroke, and composite cardiovascular disease outcomes. }
    \label{fig:fig_3}
\end{figure*}

\subsection{Data splitting and model development}

The cohort was randomly partitioned into training (70\%), validation (15\%), and held-out test (15\%) sets using stratified sampling, while preserving outcome prevalence across splits. Traditional and advanced ML models were evaluated for incident CVD prediction, including logistic regression, random forest, XGBoost, MLP, FT-Transformer, and TabNet. Logistic regression served as a linear baseline, whereas tree-based and deep tabular learning models were used to capture nonlinear interactions among clinical and SDOH variables. Model development incorporated class-weighting strategies to address outcome imbalance, and final performance was evaluated exclusively on the held-out test set. 

\subsection{Evaluation and interpretability}

Model performance was evaluated primarily using the area under the receiver operating characteristic curve (AUROC) on the held-out test set. Receiver operating characteristic (ROC) curves were generated to compare discrimination performance. Traditional and advanced ML models were evaluated for incident CVD prediction. Bootstrap-based 95\% confidence intervals were additionally computed for AUROC estimates. To improve model interpretability, SHAP analysis was performed for the XGBoost model to quantify the relative importance of predictive features and feature domains. Mean absolute SHAP values were used to identify the most influential clinical and nonclinical predictors, and domain-level importance summaries were generated across socioeconomic, psychosocial, behavioral, and environmental categories.

\section{Results}

\subsection{Overall model performance}

Traditional and advanced ML models demonstrated moderate-to-strong discrimination in predicting incident cardiovascular disease on the held-out test set (Fig.~2). For composite CVD prediction, MLP, FT-Transformer, random forest, and XGBoost achieved the strongest overall discrimination with AUROC values of approximately 0.80--0.82, while logistic regression showed comparatively lower performance (Fig.~2a). Similar trends were observed across heart failure, coronary heart disease, and stroke prediction tasks, where nonlinear tree-based and deep tabular models consistently outperformed the linear baseline (Fig.~2b). Among the evaluated approaches, XGBoost and FT-Transformer demonstrated comparable performance across most outcomes, while XGBoost additionally provided more readily interpretable feature attribution through SHAP analysis.

\subsection{Clinical feature importance}

Global SHAP analysis of the composite CVD XGBoost model identified several clinical variables as the highest-ranked contributors to predicted cardiovascular risk (Fig.~3a). Age, left ventricular mass, lung function (percent predicted FEV1), vitamin D levels, hypertension, diabetes mellitus, hemoglobin A1c, HDL cholesterol, urinary albumin, and corrected QT interval demonstrated the highest mean absolute SHAP values among clinical predictors. The SHAP analysis further highlighted differences in the relative contributions of individual clinical predictors to the model's cardiovascular risk predictions. 

\subsection{Contribution of social determinants of health}
Nonclinical domains also contributed meaningful predictive information (Fig.~3b). Socioeconomic variables related to health insurance status, psychosocial measures associated with social cohesion and depressive symptoms, behavioral factors, including physical activity and tobacco exposure, and environmental neighborhood characteristics all demonstrated measurable SHAP importance. Although clinical variables remained the dominant predictors, these findings suggest that social determinants of health also contribute to cardiovascular risk prediction in the JHS cohort.

\begin{figure*}[t]
    \centering
    \includegraphics[width=0.9\textwidth]{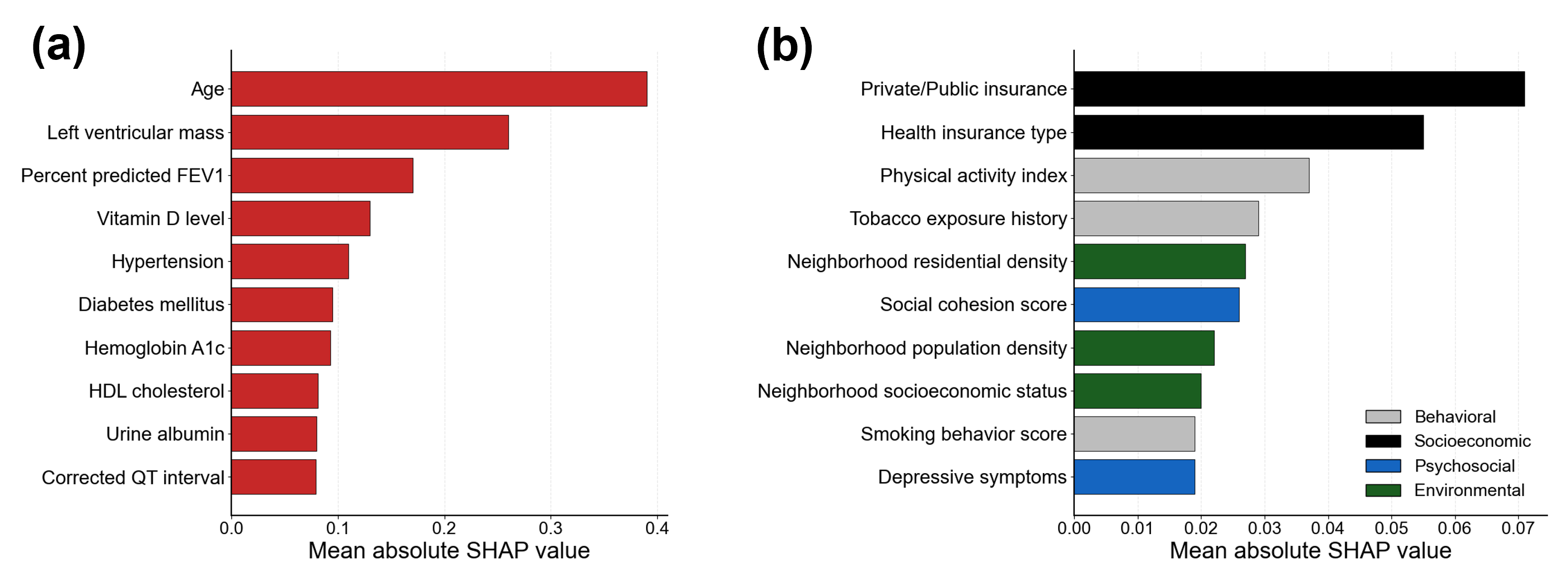}
    \caption{SHAP-based interpretation of the XGBoost model for composite cardiovascular disease prediction. (a) Top clinical predictors ranked by mean absolute SHAP values, highlighting the dominant contribution of age, cardiovascular structure/function measures, and cardiometabolic risk factors. (b) Top nonclinical predictors grouped across socioeconomic, psychosocial, behavioral, and environmental domains, demonstrating complementary contributions of social determinants of health to cardiovascular risk prediction.}
    \label{fig:workflow}
\end{figure*}

\section{Discussion}

\subsection{Comparative model performance}

In this study, traditional ML and advanced deep tabular learning approaches demonstrated moderate-to-strong discrimination for incident cardiovascular disease prediction in the JHS cohort. Tree-based models and deep tabular architectures consistently outperformed logistic regression, suggesting that nonlinear interactions among clinical variables and social determinants of health contribute meaningfully to cardiovascular risk prediction. Among the evaluated models, XGBoost, random forest, MLP, and FT-Transformer achieved comparable performance across most outcomes, with only modest AUROC differences between advanced transformer-based approaches and established tree-based methods.

\subsection{Clinical and social determinant contributions}

Clinical variables remained the highest-ranked contributors to model predictions, particularly age, left ventricular mass, cardiometabolic markers, lung function, and electrocardiographic measurements. However, socioeconomic, psychosocial, behavioral, and environmental variables also demonstrated measurable importance in SHAP analyses, indicating that social determinants of health also contribute to cardiovascular risk prediction. Variables related to insurance status, neighborhood characteristics, physical activity, smoking behavior, and psychosocial stress may partially capture broader structural and behavioral influences on cardiovascular risk that are not reflected in standard clinical assessments alone.

\subsection{Interpretability and implications for clinical ML models}

SHAP analysis provided an interpretable framework for understanding the relative contribution of individual predictors and feature domains within the XGBoost model. Compared with deep transformer-based architectures, tree-based models offered more straightforward and computationally efficient interpretation while maintaining comparable predictive performance. These findings suggest that highly complex architectures may not always provide substantial practical advantages for structured cardiovascular tabular datasets of moderate sample size. In this setting, gradient-boosted tree models combined with SHAP-based interpretation may represent a useful balance between predictive performance, interpretability, and computational efficiency in similar cohort-scale tabular datasets.

\subsection{Limitations}

Several limitations should be considered when interpreting these findings. First, this analysis was performed using a single cohort of African American adults from the JHS, and external validation in independent populations will be necessary to assess broader generalizability. Second, although multiple social determinants of health were incorporated, the available variables may not fully capture broader structural or policy-level determinants of cardiovascular outcomes. Third, the study used only baseline measurements and did not incorporate longitudinal changes in risk factors during follow-up. Finally, SHAP analyses provide measures of feature association with model predictions rather than causal relationships, and therefore, identified predictors should not be interpreted as direct causal determinants of cardiovascular disease risk.

\section*{Acknowledgments}
\label{sec:acknowledgments}
This work was supported by the National Institutes of Health (R01HL168368) to R.A. and the American Heart Association (25PRE1377496) to R.R.M.

\bibliography{Refs}




\end{document}